\documentclass[conference]{IEEEtran}
\usepackage[T1]{fontenc}
\usepackage{amsmath,amssymb,mathtools,bm}
\usepackage{graphicx}
\usepackage{booktabs}
\usepackage{cite}
\usepackage{siunitx}
\usepackage{tikz}
\usepackage{url}
\usepackage{microtype}
\usepackage{balance}

\usetikzlibrary{arrows.meta,positioning,calc,fit,shapes.geometric}
\newcommand{\Tr}{\operatorname{Tr}}
\newcommand{\corr}{\operatorname{corr}}

\begin{document}

\title{Memory Performance of an Open Quantum System for Single-Time and Two-Time Machine Learning Tasks}

\author{%
\IEEEauthorblockN{Abbas Chimeh and Arash Mousavi}
\IEEEauthorblockA{\textit{Quantum Machine Learning Lab, Department of Physics, College of Science}\\
\textit{Quantum Matter Lab, Department of Physics, College of Science}\\
University of Tehran, Tehran, Iran\\
Corresponding author: \texttt{chimeh@ut.ac.ir}}
}

\maketitle

\begin{abstract}
Quantum reservoir computing (QRC) is a recurrent machine-learning framework in which a fixed quantum dynamical system maps an input sequence into a temporal feature representation that a trained readout uses to perform a task. We investigate how an open quantum reservoir supports two distinct sequence-reconstruction tasks: recovery of an individual input sample (single-time memory) and recovery of a selected product involving current and delayed samples (two-time memory). The comparison is carried out in a coherently driven, dissipative network of three coupled qubits, using time-multiplexed observables and matched linear-readout evaluations for Legendre orders one to three. We scan ten coherent-exchange strengths over a broad range of dissipation rates. Single-time memory generally yields higher peak and logarithmic-range-averaged capacities, whereas two-time memory exhibits distinct dissipation profiles and, for third-order targets, exceeds single-time memory over two separated dissipation intervals. Across the coupling sweep, first-order two-time peak capacity shows the larger relative endpoint gain, while higher-order single-time capacities respond more strongly to coupling. The results show that reconstruction of individual samples and representation of pairwise temporal relations are distinct computational properties; single-time benchmarks alone therefore provide an incomplete assessment of a reservoir's sequence-processing capability.
\end{abstract}


\section{Introduction}
Sequential machine-learning problems require models to retain information about earlier observations while forming useful representations of relations across time. Recurrent learning systems address this need by maintaining an evolving state from which task-relevant outputs can be decoded. Reservoir computing (RC) offers a lightweight realization: a fixed dynamical system transforms an input stream into a history-dependent state representation, while training is confined to a comparatively simple readout. This separation underlies echo-state and liquid-state approaches to recurrent computation \cite{Jaeger2001,Maass2002}. Quantum reservoir computing (QRC) uses an open quantum system as the dynamical substrate, with input-dependent state evolution and measured observables supplying the features for the readout \cite{FujiiNakajima2017,Gotting2023}. Spin-network implementations have been analyzed using information-processing capacity (IPC), including the roles of input-injection frequency, time multiplexing, and measured observables \cite{MartinezPena2023}; related studies have examined how particle statistics and Hilbert-space structure affect linear and nonlinear memory \cite{Llodra2023}. Hybrid and feedback-based QRC architectures provide additional ways of accessing temporal information, including approaches designed to mitigate information loss associated with measurement \cite{Nokkala2024,Kobayashi2024}.

A central question for a recurrent learning system is not only how long information persists, but also which functions of the input history can be recovered from its current state representation. Short-term memory capacity (STMC) conventionally evaluates reconstruction of input samples at specified delays. The IPC framework generalizes this assessment to functions of one or more input samples, often using orthogonal polynomial targets such as Legendre polynomials for uniformly distributed inputs \cite{Dambre2012,Llodra2023}. Since the readout is trained for a specified target, memory performance is task dependent: a reservoir that reconstructs individual samples well need not represent nonlinear relations between samples at different times with the same efficiency. Task-specific performance can therefore differ from trends suggested by an aggregate IPC measure \cite{Hulser2023}. This motivates evaluating temporal representations with more than one reconstruction task.

A comparison between two selected families of target functions is particularly instructive. Single-time memory tests reconstruction of an individual input component, whereas two-time memory tests reconstruction of a product involving the current and a delayed input. In a sequence-learning interpretation, the first target probes the accessibility of information about one sample, while the second probes whether the reservoir representation makes a selected relation between samples linearly decodable.

The temporal representation generated by a quantum reservoir is shaped by both coherent dynamics and dissipation. Local losses can act as a tunable control parameter rather than solely as a source of degradation \cite{Sannia2024}; studies of spin networks have shown that the relationship between dissipation, input timescale, entanglement, and memory is task dependent \cite{Kora2024}. Other work has examined coherence and noise in many-body QRC \cite{Palacios2024}, dissipation-dependent encoding in driven-dissipative nonlinear oscillators \cite{Cheamsawat2025}, and the extension of memory through non-Markovian dynamics \cite{Sannia2026}. Particularly relevant here, Götting et al. connected the dissipation dependence of single-time memory capacity to the optical absorption spectrum of a driven quantum reservoir \cite{Gotting2025PRL}. That result motivates examining whether a reservoir's performance on an individual-input task also characterizes its ability to represent relations between inputs at different times. We do not calculate optical absorption; instead, we directly compare the two reconstruction tasks under the same reservoir dynamics and readout representation.

Here, we provide a task-level characterization of a coherently driven, dissipative, fully connected three-qubit reservoir. Specifically, we (i) compare single-time and selected two-time reconstruction using the same time-multiplexed features, matched input sequences, and paired numerical realizations; (ii) map the dissipation dependence at three representative coupling strengths and the peak-capacity dependence across ten coherent-exchange strengths, $J_0=2^{-m}$ for $m=0,\ldots,9$; and (iii) contrast peak capacity with logarithmic-range-averaged capacity to expose differences in the shapes of the task-dependent response profiles. For Legendre orders $n=1,2,3$, single-time memory generally has the larger peak and integrated capacity, but the two-time curves exhibit distinct dissipation profiles; for third-order targets, two-time capacity exceeds single-time capacity over two disjoint intervals. The coupling sweep further shows that the relative response of the two memory types depends on Legendre order. These results establish that input retention and the representation of pairwise temporal relations are distinct properties of a recurrent quantum learning system and should be assessed separately.

\section{Driven-Dissipative Quantum Reservoir}
\subsection{Three-Qubit Network and Input Encoding}
We consider three two-level systems with $\hbar=1$. In a frame resonant with the coherent input drive, the reservoir Hamiltonian is
\begin{equation}
H(t)=H_0+\Omega s(t)\Sigma_y,
\label{eq:H}
\end{equation}
Here, $\Omega$ is a fixed drive scale, set to $1$ in the numerical units used in the code. The time-independent exchange Hamiltonian and collective input operator are
\begin{align}
H_0 &= \sum_{i<j}J_{ij}
\left(\sigma_+^{(i)}\sigma_-^{(j)}+\sigma_-^{(i)}\sigma_+^{(j)}\right),
\label{eq:H0}\\
\Sigma_y &= \sum_{i=1}^{3}\sigma_y^{(i)}.
\label{eq:Sy}
\end{align}
The input is piecewise constant during each input cycle: $s(t)=s_k$ in cycle $k$, where the independent samples $s_k$ are drawn uniformly from $[0,1]$. Thus, $s_k$ modulates the fixed collective drive amplitude $\Omega$. The interaction coefficients form a real, symmetric matrix with zero diagonal. For each seeded run, the three off-diagonal couplings are drawn from independent Gaussian variates and rescaled according to Eq.~\eqref{eq:Jnorm}, so that the largest absolute eigenvalue of the coupling matrix is $J_0$:
\begin{equation}
\max_j |\lambda_j(\mathbf{J})|=J_0.
\label{eq:Jnorm}
\end{equation}
For a given run index, the same random coupling pattern and input sequence are reused across all ten values of $J_0$. Thus, changing $J_0$ rescales a fixed interaction pattern rather than replacing it with an unrelated network. The same pseudo-random feature-noise and null-target streams are also reused at a fixed decay-grid index across the coupling sweep. These choices make the coupling comparisons paired by run and grid index; they do not remove the run-to-run variation of the inputs or noise.

\subsection{Local Dissipation}
The reservoir state, which carries the recurrent representation of the input history, evolves according to the Lindblad master equation
\begin{equation}
\begin{aligned}
\dot{\rho}(t) &= -i[H(t),\rho(t)] \\
&\quad + \gamma\sum_{i=1}^{3}\left(\sigma_-^{(i)}\rho(t)\sigma_+^{(i)}
-\frac{1}{2}\left\{\sigma_+^{(i)}\sigma_-^{(i)},\rho(t)\right\}\right).
\end{aligned}
\label{eq:Lindblad}
\end{equation}
Here, $\gamma$ is the common zero-temperature amplitude-damping rate of the three qubits; the three decay channels are independent and no additional pure-dephasing or thermal-excitation channels are included. The operators $H_0$ and $\Sigma_y$ are defined in Eqs.~\eqref{eq:H0} and~\eqref{eq:Sy}. The coherent coupling scale $J_0$, the drive scale $\Omega$, and the decay rate $\gamma$ are varied or fixed independently. We use the input-cycle duration $T_c$ as the time unit and set $T_c=1$ and $\hbar=1$, so $J_{ij}$, $J_0$, $\gamma$, and $\Omega$ are expressed in inverse-cycle units; in the simulation, $\Omega=1$. The dynamics are Markovian and described by a Lindblad master equation \cite{Manzano2020}.

\subsection{Time-Multiplexed Feature Representation}
\begin{figure}[!t]
\centering
\begin{tikzpicture}[
    font=\scriptsize,
    >=Latex,
    line cap=round,
    line join=round,
    node distance=0.32cm,
    block/.style={
        draw=black!75,
        fill=black!1,
        rounded corners=2.2pt,
        line width=0.75pt,
        align=center,
        minimum width=7.55cm,
        minimum height=0.55cm,
        inner xsep=7pt,
        inner ysep=4.5pt
    },
    input/.style={block, draw=blue!70!black, fill=blue!4},
    drive/.style={block, draw=blue!70!black, fill=blue!2},
    reservoir/.style={
        draw=teal!55!black,
        fill=teal!2,
        rounded corners=3pt,
        line width=0.9pt,
        minimum width=7.55cm,
        minimum height=3.40cm,
        inner sep=0pt
    },
    qubit/.style={
        circle,
        draw=blue!65!black,
        fill=blue!7,
        line width=0.85pt,
        minimum size=0.50cm,
        inner sep=0pt,
        font=\scriptsize\bfseries
    },
    exchange/.style={draw=teal!60!black, line width=1.05pt},
    decay/.style={-{Latex[length=1.55mm,width=1.2mm]}, draw=red!78!black,
                  densely dashed, line width=0.78pt},
    flow/.style={-{Latex[length=1.9mm,width=1.5mm]}, draw=black!82,
                 line width=0.82pt, shorten <=0pt, shorten >=0pt},
    note/.style={font=\tiny, text=black!72, align=center},
    edgeLabel/.style={font=\scriptsize, fill=white, inner sep=1.2pt,
                      text=teal!45!black}
]

\node[input] (input)
    {Input stream: $s_k\sim\mathcal{U}[0,1]$ (independent samples)};
\node[drive, below=of input, minimum height=0.76cm] (drive)
    {Coherent input injection: $H_{\mathrm{in}}(t)=\Omega s_k\,\Sigma_y$\\
     during input cycle $k$};
\node[reservoir, below=of drive] (res) {};
\node[block, below=of res, minimum height=0.76cm] (measure)
    {Local readout: $z_i(t)=\langle\sigma_z^{(i)}\rangle$\\
     sampled $V=20$ times per input cycle};
\node[block, below=of measure, minimum height=0.76cm] (features)
    {Time-multiplexed feature vector: $\mathbf{x}_k\in\mathbb{R}^{3V}=\mathbb{R}^{60}$\\
     plus bias};
\node[block, below=of features, minimum height=1.12cm] (targets)
    {Temporal reconstruction targets ($n=1,2,3$):\\
     single-time $P_n(u_{k-\tau})$\\
     two-time $P_n(u_k)P_n(u_{k-\tau})$\\
     at $\tau=0$: current-sample / square target};
\node[block, below=of targets, minimum height=0.88cm] (readout)
    {Linear readout trained by least squares; test-set $\mathrm{corr}^2$;\\
     sum over delays above the task-specific null cutoff};

\draw[flow] (input.south) -- (drive.north);
\draw[flow] (drive.south) -- (res.north);
\draw[flow] (res.south) -- (measure.north);
\draw[flow] (measure.south) -- (features.north);
\draw[flow] (features.south) -- (targets.north);
\draw[flow] (targets.south) -- (readout.north);

\node[font=\scriptsize\bfseries, text=teal!50!black]
    at ($(res.center)+(0,1.34)$) {Fully Connected Three-Qubit Reservoir};
\node[qubit] (q1) at ($(res.center)+(0,0.10)$) {$q_1$};
\node[qubit] (q2) at ($(res.center)+(-0.78,-1.25)$) {$q_2$};
\node[qubit] (q3) at ($(res.center)+(0.78,-1.25)$) {$q_3$};
\draw[exchange] (q1) -- node[pos=0.53, above left=0pt, edgeLabel] {$J_{12}$} (q2);
\draw[exchange] (q1) -- node[pos=0.53, above right=0pt, edgeLabel] {$J_{13}$} (q3);
\draw[exchange] (q2) -- node[pos=0.50, below=2pt, edgeLabel] {$J_{23}$} (q3);

\draw[decay] (q1.north) -- ++(0,0.48);
\node[note, text=red!75!black, anchor=west] at ($(res.center)+(0.12,0.60)$) {$\gamma$};
\draw[decay] (q2.west) -- ++(-0.42,0);
\node[note, text=red!75!black, anchor=east] at ($(res.center)+(-1.43,-1.25)$) {$\gamma$};
\draw[decay] (q3.east) -- ++(0.42,0);
\node[note, text=red!75!black, anchor=west] at ($(res.center)+(1.43,-1.25)$) {$\gamma$};
\end{tikzpicture}
\caption{Reservoir-computing pipeline for the driven-dissipative three-qubit system. Independent inputs $s_k\sim\mathcal{U}[0,1]$ modulate a collective coherent drive. The reservoir has three exchange links $J_{ij}$ and local amplitude damping at rate $\gamma$. The three local population imbalances are sampled $V=20$ times per input cycle to form a 60-component temporal feature vector plus bias. The same reservoir representation is supplied to trained linear readouts for the single-time and selected two-time reconstruction tasks. The single-time family includes the contemporaneous target at zero delay; the two-time family includes the implemented zero-delay square as well as positive-delay products. The delay-resolved squared correlations are accumulated up to an empirical, task-specific null-correlation cutoff.}
\label{fig:schematic}
\end{figure}
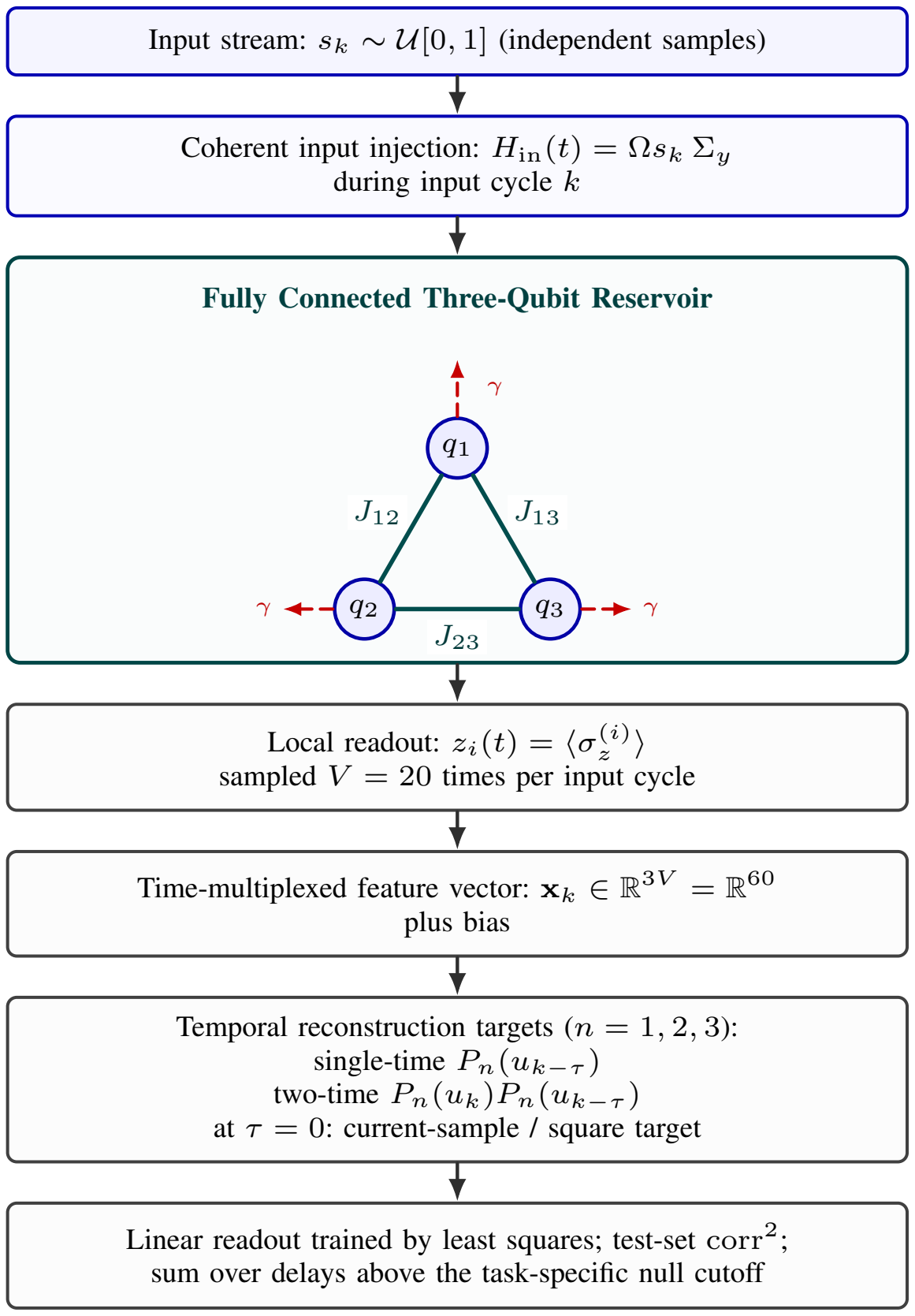

The measured observables are the local population imbalances
\begin{equation}
z_i(t)=\Tr\!\left[\rho(t)\sigma_z^{(i)}\right],\qquad i=1,2,3.
\end{equation}
Within each input cycle, each observable is sampled at $V=20$ equally spaced intermediate times, $t_v=vT_c/20$ for $v=1,\ldots,20$. The three traces form a 60-component feature vector $\mathbf{x}_k\in\mathbb{R}^{60}$ at each input step, with a constant bias feature appended for regression. From a machine-learning perspective, this time-multiplexed vector is the reservoir's evolving representation of the input history; a trained linear readout is then asked to decode the selected temporal targets from this shared representation. The reservoir is initialized in the zero-input steady state of the open-system model with Hamiltonian $H_0$ and local damping rate $\gamma$ for the chosen coupling matrix $\mathbf{J}$, and the first twelve input cycles are discarded as a warm-up. The readout uses expectation values of the local $\sigma_z$ operators; the simulation does not sample projective measurement outcomes or include measurement back-action. The reservoir-to-feature-to-readout pipeline is summarized in Fig.~\ref{fig:schematic}.

\section{Temporal Reconstruction Tasks and Memory Capacity}
\subsection{Single-Time and Two-Time Reconstruction Targets}
The applied drive samples $s_k$ are uniform on $[0,1]$. For the memory targets, we transform them to the Legendre domain,
\begin{equation}
u_k=2s_k-1\in[-1,1].
\label{eq:rescale}
\end{equation}
Equation~\eqref{eq:rescale} maps the uniformly distributed drive samples into the natural domain of the Legendre polynomials; the drive in Eq.~\eqref{eq:H} itself remains proportional to $s_k$. The first three Legendre polynomials are
\begin{align}
P_1(u)&=u,\\
P_2(u)&=\frac{1}{2}(3u^2-1),\\
P_3(u)&=\frac{1}{2}(5u^3-3u).
\end{align}
They are mutually orthogonal with respect to the uniform distribution on $[-1,1]$ (although the standard $P_n$ are not unit-normalized). For each Legendre order $n\in\{1,2,3\}$, we compare two target families. The single-time targets are
\begin{equation}
y_{k,n,\tau}^{(\mathrm{st})}=P_n(u_{k-\tau}),
\label{eq:single}
\end{equation}
and the selected two-time targets are
\begin{equation}
y_{k,n,\tau}^{(\mathrm{tt})}=P_n(u_k)P_n(u_{k-\tau}).
\label{eq:two}
\end{equation}
The single-time target at $\tau=0$ is the contemporaneous input component $P_n(u_k)$; positive delays probe reconstruction of earlier samples. For the two-time family, positive delays combine two distinct input samples. As in the archived calculation, the delay range also includes $\tau=0$, where the target is $P_n(u_k)^2$, a nonlinear function of the current sample. We retain this convention and use ``two-time memory capacity'' to denote the capacity of this selected two-time family, including its implemented zero-delay term. Thus, the reported two-time capacity is not restricted to positive-delay cross-time contributions.

The six selected target families form a subset of the broader IPC construction. In particular, the two-time family includes same-order products but not mixed-order products $P_p(u_k)P_q(u_{k-\tau})$ with $p\ne q$, nor products involving more than two distinct input samples. The zero-delay square is also not itself a member of the orthogonal multi-index basis for independent input samples. Accordingly, the capacities reported here characterize the two specified memory families; they are not intended as a complete orthogonal IPC decomposition. For each $n$, the single-time and two-time capacities use the same reservoir features, input sequence, train/test split, and feature-noise realization, enabling a matched comparison of their distinct reconstruction demands.
\subsection{Linear Readout Training and Capacity Definition}
For each $(J_0,\gamma)$ and seeded run, the time-multiplexed observables form the feature matrix supplied to the supervised readout stage. Each feature is centered and scaled using the mean and standard deviation estimated from the 1000 training samples, and a bias column is added. Six separate multi-output least-squares fits are performed: one for each of the three single-time orders and one for each of the three two-time orders. Each fit predicts the twelve delay targets ($\tau=0,\ldots,11$) jointly as twelve output columns. Thus, delays are fitted jointly within each memory type and Legendre order, while the six fits are performed separately. The input stream contains a twelve-cycle warm-up, followed by 1000 training steps and a subsequent 1000 test steps. The solver uses a relative singular-value cutoff of $10^{-6}$.

A finite-shot readout-noise proxy is included by adding independent, zero-mean Gaussian perturbations to the classical readout features (not to the Hamiltonian or Lindblad evolution), with standard deviation $N_{\mathrm{shot}}^{-1/2}=10^{-3}$ and $N_{\mathrm{shot}}=10^6$. This is a state-independent additive Gaussian approximation: it does not reproduce the state-dependent binomial variance of projective $\sigma_z$ measurements, nor does it include measurement back-action or trajectory sampling. The reported capacities therefore characterize noisy expectation-value readout under this specified feature-noise model, not a full finite-shot measurement simulation.

For memory type $a\in\{\mathrm{st},\mathrm{tt}\}$, Legendre index $n$, and delay $\tau$, the delay-resolved capacity is the squared Pearson correlation between the test-set target and the trained prediction:
\begin{equation}
C_{n,a}^{(\tau)}=\corr^2\!\left(\widehat{y}_{k,n,\tau}^{(a)},y_{k,n,\tau}^{(a)}\right).
\label{eq:delaycap}
\end{equation}
In Eqs.~\eqref{eq:delaycap} and \eqref{eq:totalcap}, dependence on $J_0$, $\gamma$, and the reservoir realization is suppressed for compactness. We define the single-time or two-time memory capacity for each selected target family by summing its delay-resolved contributions from $\tau=0$ up to, but excluding, the first delay below its empirical null-correlation cutoff:
\begin{equation}
M_{n,a}=\sum_{\tau=0}^{\tau_{\mathrm{cut},n,a}-1} C_{n,a}^{(\tau)}.
\label{eq:totalcap}
\end{equation}
Here, $\tau_{\mathrm{cut},n,a}$ is the first tested delay for which $C_{n,a}^{(\tau)}$ falls below the task-specific cutoff. The calculation stops at this first crossing; later delays are not added even if a subsequent correlation rises above the cutoff. If no crossing occurs among the twelve tested delays, all twelve contributions are included. We use ``memory capacity'' in this operational, selected-target sense; the two reported families should not be confused with a complete sum over the orthogonal tasks required for total IPC.

For each target family, the empirical cutoff is estimated from 500 independent null target sequences. For a single-time target, these have the form $P_n(2U-1)$; for a two-time target, they have the form $P_n(2U-1)P_n(2V-1)$, where $U$ and $V$ are independent uniform random variables on $[0,1]$. For each seeded run and decay rate, the cutoff is the largest squared Pearson correlation between the delay-zero readout prediction and the 500 null targets. It is an empirical random-correlation cutoff, not a $p$-value or a calibrated statistical-significance test, and it depends on the finite null sample. The two-time null distribution matches the positive-delay two-time target, but not the zero-delay square $P_n(u_k)^2$; this qualification follows from retaining the implemented $\tau=0$ convention. The archive stores aggregate capacities after thresholding, not delay-resolved correlations or individual cutoffs, so the positive-delay contribution cannot be isolated retrospectively.
\section{Computational Evaluation Protocol}
The coupling sweep contains ten interaction strengths, $J_0=2^{-m}$ for $m=0,\ldots,9$, spanning $1$ to $1/512$. Fifteen seeded runs are evaluated at each coupling. Each run index uses a fixed random coupling pattern and input sequence across all $J_0$ values; the feature-noise and null-target streams are also paired across couplings at a fixed dissipation-grid index. The ensemble spread therefore combines variations in the coupling realization, input sequence, and noise/null-target draws; it is not a measure of coupling disorder alone. The detailed dissipation-dependent curves are shown for $J_0=0.25$, $0.5$, and $1$ in Figs.~\ref{fig:J05}, \ref{fig:J025}, and \ref{fig:J1}; Fig.~\ref{fig:peakcoupling} summarizes peak single-time and two-time capacities across all ten values. The decay-rate grid contains 100 logarithmically spaced points between $10^{-4}$ and $10^3$. Propagation is performed at the 66 grid points spanning approximately $8.11\times10^{-3}\leq\gamma\leq3.20\times10^{2}$; the remaining 34 entries in the archived arrays are zero placeholders, not simulated results, and are excluded from all figures and numerical averages.

The propagation is implemented with QuTiP 5.2.2 \cite{QuTiP5}. The three-qubit density operator is represented by 64 real coefficients in a real Pauli-string basis. For each decay rate and coupling realization, the input-dependent propagator is evaluated at 12 Chebyshev nodes across $s\in[0,1]$ and interpolated for the input samples. Each input cycle has duration $T_c=1$ and is divided into 20 equal substeps; the three $\sigma_z$ expectation values are sampled at the end of each substep, so the feature vector contains 20 samples per qubit per input cycle. These are numerical strategies for propagating the Lindblad dynamics in Eq.~\eqref{eq:Lindblad}; a systematic convergence study with respect to the number of Chebyshev nodes and the time-multiplexing resolution is not included in the archived results.

For Fig.~\ref{fig:peakcoupling}, we define the peak memory capacity at fixed $J_0$ as the maximum of the ensemble-mean curve over the 66 simulated dissipation rates, as specified in Eq.~\eqref{eq:peakcap}. Writing $\mu_{n,a}(J_0,\gamma)=N_r^{-1}\sum_{r=1}^{N_r}M_{n,a}^{(r)}(J_0,\gamma)$, the plotted grid maximum and its location are
\begin{equation}
\begin{aligned}
M_{n,a}^{\mathrm{pk}}(J_0)
&=\max_{\gamma\in\Gamma_{\mathrm{sim}}}\mu_{n,a}(J_0,\gamma),\\
\gamma^*_{n,a}(J_0)
&=\arg\max_{\gamma\in\Gamma_{\mathrm{sim}}}\mu_{n,a}(J_0,\gamma).
\end{aligned}
\label{eq:peakcap}
\end{equation}
The error bar is the population standard deviation across the $N_r=15$ seeded runs, evaluated at this common grid-peak rate $\gamma^*_{n,a}$. It represents the spread of the combined seeded runs, not the standard error of the mean or a confidence interval. The peak is a maximum on the sampled 66-point grid, not a continuously optimized dissipation rate. Selecting it from the ensemble-mean curve keeps the definition consistent with the peak markers in Figs.~\ref{fig:J05}--\ref{fig:J1}, rather than averaging individually optimized peaks that may occur at different rates.

\section{Results}
\subsection{Single-Time and Two-Time Memory Capacity at the Reference Coupling}
\begin{figure*}[!t]
\centering
\includegraphics[width=\textwidth]{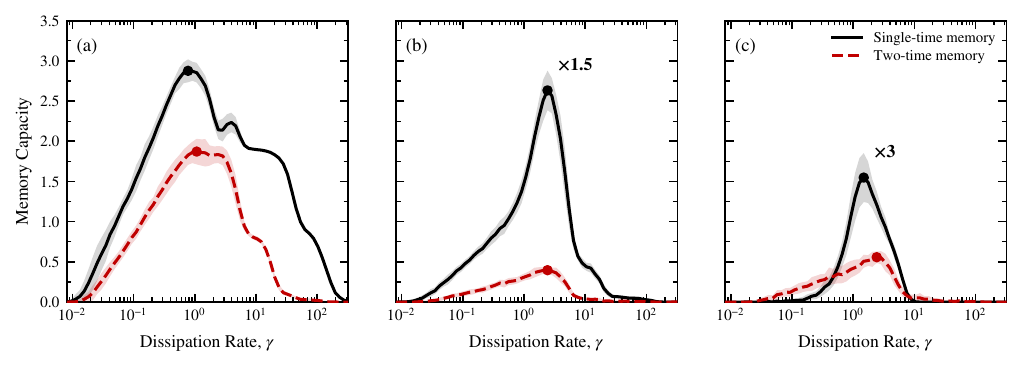}
\caption{Single-time and two-time memory capacities at the reference coupling $J_0=0.5$. Panels (a)--(c) show Legendre orders $n=1,2,3$. Black solid and red dashed curves denote single-time and two-time memory, respectively; shading shows one population standard deviation across 15 seeded runs, and filled circles mark maxima of the ensemble-mean curves. For $n=3$, the two-time capacity exceeds the single-time capacity over two disjoint dissipation intervals, despite its lower peak and logarithmic-range average. For $n=2$, only a very small two-time excess appears at the two highest simulated decay rates. The two-time family includes $\tau=0$, where its target is $P_n(u_k)^2$, in addition to positive-delay current--past products. For display, panel (b) is multiplied by 1.5 and panel (c) by 3; the values are unscaled in Table~\ref{tab:logavg}.}
\label{fig:J05}
\end{figure*}

The comparison below evaluates both target families using the same reservoir feature representation and matched numerical realizations. It therefore asks how the same recurrent dynamics support two different readout tasks, rather than comparing separately designed reservoirs. We first take $J_0=0.5$ as the reference interaction scale. Figure~\ref{fig:J05} compares single-time and two-time memory capacity at each Legendre order. For $n=1$, the single-time capacity remains above the two-time capacity throughout the computed dissipation range; their maxima are 2.88 at $\gamma\simeq0.77$ and 1.87 at $\gamma\simeq1.07$, respectively. For $n=2$, the maxima occur at approximately the same decay rate, $\gamma\simeq2.42$, and are 1.76 for single-time memory and 0.264 for two-time memory. The $n=3$ comparison is more distinctive: the single-time maximum is 0.516 at $\gamma\simeq1.48$, whereas the two-time maximum is 0.186 at $\gamma\simeq2.42$. Despite its lower maximum and lower logarithmic-range average, the two-time capacity exceeds the single-time capacity over two disjoint intervals, approximately $0.022\lesssim\gamma\lesssim0.48$ and $8.90\lesssim\gamma\lesssim120.45$. At the two highest simulated dissipation points, the two-time aggregate is also marginally above the single-time aggregate for $n=2$, but the maximum difference is below $6.6\times10^{-4}$. The central contrast is therefore not simply that two-time memory is smaller: its dependence on dissipation differs from that of single-time memory, especially at the highest Legendre order.

\begin{figure*}[!t]
\centering
\includegraphics[width=\textwidth]{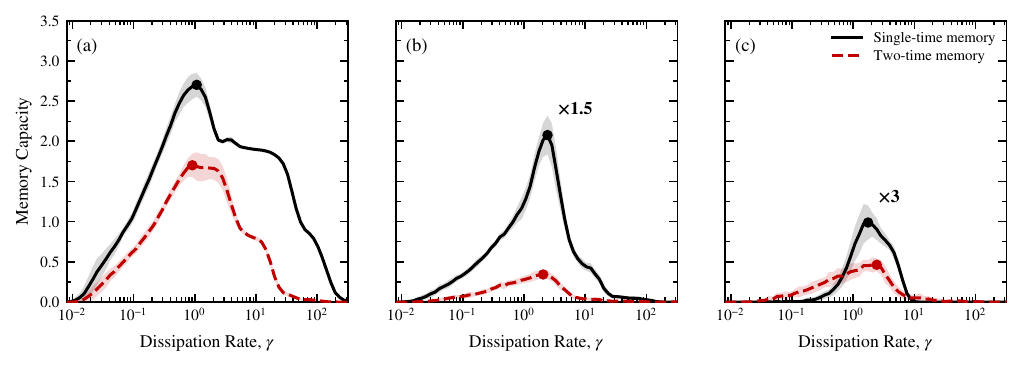}
\caption{Comparison with Fig.~\ref{fig:J05} after reducing the interaction scale to $J_0=0.25$. The logarithmic-range-averaged single-time and two-time capacities both decrease, but the reduction is more pronounced for higher-order single-time memory. In panel (c), the two-time capacity exceeds the single-time capacity over two disjoint dissipation intervals, although its peak and integrated capacity remain lower. The two-time family includes its $\tau=0$ square target as well as positive-delay products. Line styles, shaded standard-deviation bands, filled maximum markers, panel multipliers, and the vertical range are the same as in Fig.~\ref{fig:J05}.}
\label{fig:J025}
\end{figure*}

Figure~\ref{fig:J025} shows how the comparison changes when the interaction scale is reduced to $J_0=0.25$. Both memory capacities decrease in their logarithmic-range averages, but the reduction depends on memory type and polynomial order. Relative to $J_0=0.5$, the single-time averages fall by approximately 9\%, 19\%, and 33\% for $n=1,2,3$, whereas the two-time averages fall by approximately 14\%, 17\%, and 18\%. Weakening the coupling therefore reduces first-order two-time memory somewhat more, affects the second-order capacities comparably, and suppresses third-order single-time memory more strongly. The third-order single-time peak falls from 0.516 to 0.330 (about 36\%), while the two-time peak falls from 0.186 to 0.155 (about 17\%). In panel (c), the two-time capacity exceeds the single-time capacity over two disjoint dissipation intervals. Thus, changing the coherent interaction strength does not scale the two memory types uniformly.

To compare the coupling dependence beyond the maxima, we calculate the logarithmic-range average of the ensemble-mean capacity,
\begin{equation}
\overline{\mu}_{n,a}(J_0)=\frac{1}{\ln(\gamma_{\max}/\gamma_{\min})}
\int_{\gamma_{\min}}^{\gamma_{\max}}\mu_{n,a}(J_0,\gamma)\,d\ln\gamma,
\label{eq:logavg}
\end{equation}
where $\gamma_{\min}=8.11\times10^{-3}$ and $\gamma_{\max}=3.20\times10^{2}$ are the endpoints of the simulated interval. The integral is evaluated by trapezoidal integration over the 66 simulated $\gamma$ points. Table~\ref{tab:logavg} reports unscaled averages at the three representative coupling strengths. We also report $R_n=\overline{\mu}_{n,\mathrm{tt}}/\overline{\mu}_{n,\mathrm{st}}$, the ratio of two-time to single-time average capacity at the same Legendre order. All six averages increase between the displayed coupling strengths, but the ratios show that the relative balance between the two memory types changes with coupling. These integrated trends need not imply pointwise ordering at every decay rate.

\begin{table}[!t]
\centering
\caption{Logarithmic-range-averaged single-time and two-time memory capacities. Values are unscaled and obtained by trapezoidal integration over the 66 simulated $\gamma$ points. $R_n$ is the ratio of two-time to single-time average capacity at the same Legendre order.}
\label{tab:logavg}
\footnotesize
\setlength{\tabcolsep}{4.2pt}
\renewcommand{\arraystretch}{1.08}
\begin{tabular}{lccc}
\toprule
Memory type & $J_0=0.25$ & $J_0=0.5$ & $J_0=1$\\
\midrule
Single-time, $n=1$ & 1.345 & 1.484 & 1.710\\
Two-time, $n=1$ & 0.658 & 0.761 & 0.838\\
Ratio, $R_1$ & 0.49 & 0.51 & 0.49\\
\midrule
Single-time, $n=2$ & 0.338 & 0.419 & 0.504\\
Two-time, $n=2$ & 0.062 & 0.075 & 0.084\\
Ratio, $R_2$ & 0.18 & 0.18 & 0.17\\
\midrule
Single-time, $n=3$ & 0.058 & 0.086 & 0.107\\
Two-time, $n=3$ & 0.042 & 0.051 & 0.056\\
Ratio, $R_3$ & 0.73 & 0.60 & 0.52\\
\bottomrule
\end{tabular}
\end{table}

\begin{figure*}[!t]
\centering
\includegraphics[width=\textwidth]{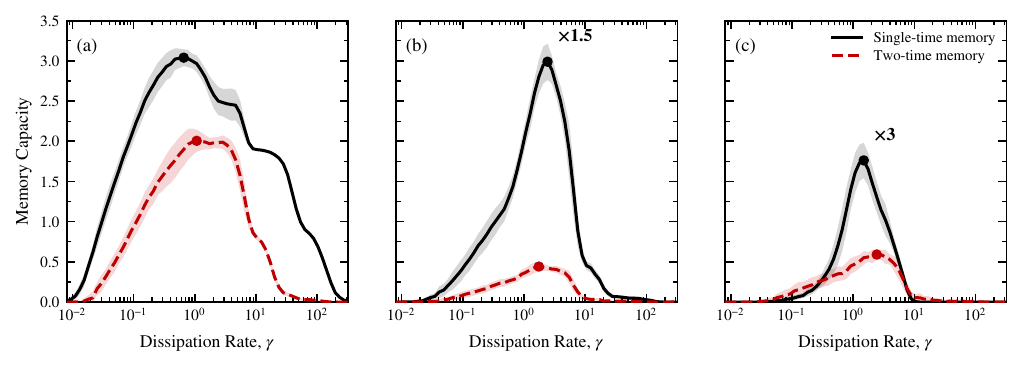}
\caption{Comparison with Fig.~\ref{fig:J05} after increasing the interaction scale to $J_0=1$. All six logarithmic-range averages increase, but the gain is larger for single-time than for two-time memory at $n=2,3$, and is similar for the two $n=1$ tasks. The ratio $R_3$ decreases with increasing coupling, indicating that the integrated third-order single-time capacity is enhanced more strongly than the two-time capacity. As in Figs.~\ref{fig:J05} and~\ref{fig:J025}, the third-order two-time capacity exceeds its single-time counterpart over two disjoint dissipation intervals, although its peak and integrated capacity remain smaller. Line styles, shaded standard-deviation bands, filled maximum markers, panel multipliers, and the vertical range are the same as in Fig.~\ref{fig:J05}.}
\label{fig:J1}
\end{figure*}

Increasing the coupling from $J_0=0.5$ to $1$ raises all six logarithmic-range averages, but the two memory types again respond differently. The single-time averages increase by approximately 15\%, 20\%, and 24\% for $n=1,2,3$, compared with about 10\%, 11\%, and 9\% for two-time memory. Over the full $J_0=0.25$--$1$ interval, the single-time averages rise by about 27\%, 49\%, and 85\%, whereas the two-time averages rise by about 27\%, 35\%, and 32\%. Thus, the coupling dependence is similar for the first-order tasks but increasingly favors single-time memory at higher order. This is reflected in Table~\ref{tab:logavg}: $R_3$ decreases from 0.73 to 0.52 as $J_0$ increases, while $R_1$ remains close to 0.5 and $R_2$ close to 0.17--0.18. Figure~\ref{fig:peakcoupling} gives a complementary peak-based view across all ten coupling strengths. Peak and dissipation-integrated capacities need not show identical relative coupling dependence because the locations and widths of their dissipation profiles differ.

\subsection{Peak Memory Capacity Across the Full Coupling Sweep}
\begin{figure*}[!t]
\centering
\includegraphics[width=\textwidth]{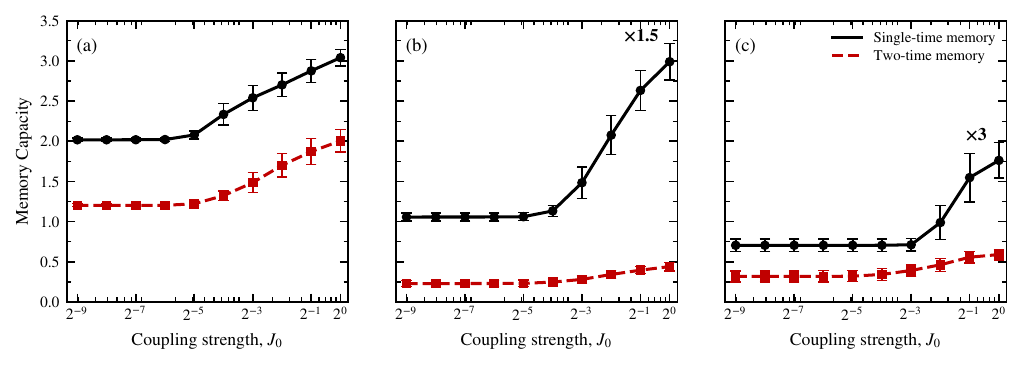}
\caption{Grid-peak single-time and two-time memory capacities as a function of the interaction scale $J_0$. Panels (a)--(c) correspond to Legendre orders $n=1,2,3$. For each coupling and memory type, the plotted value is the maximum of the ensemble-mean capacity over the 66 simulated dissipation rates. Error bars denote one population standard deviation across the 15 seeded runs, evaluated at the same grid point $\gamma^*$ that maximizes the ensemble-mean curve; they show run-to-run spread, not the standard error of the mean or a confidence interval. The spread includes the seeded coupling, input, feature-noise, and null-target variations described in the Methods. Black solid circles denote single-time memory and red dashed squares denote two-time memory. For display, panel (b) is multiplied by 1.5 and panel (c) by 3; all three panels share the same vertical range.}
\label{fig:peakcoupling}
\end{figure*}

Figures~\ref{fig:J05}--\ref{fig:J1} expose the different dissipation profiles at three representative interaction strengths. Figure~\ref{fig:peakcoupling} follows the grid-peak capacities across all ten values of $J_0$. At every coupling and for all three Legendre orders, the single-time peak is larger than the corresponding two-time peak. The relative separation, however, depends on order: at the weakest coupling, the two-time-to-single-time peak ratios are approximately 0.60, 0.22, and 0.45 for $n=1,2,3$; at $J_0=1$, they are approximately 0.66, 0.15, and 0.34. Thus, increasing the interaction strength slightly increases the relative first-order two-time peak, but decreases the relative two-time peaks for $n=2$ and $n=3$.

All six peak capacities show a net increase between the weakest and strongest couplings in the sweep. The increase is not strictly monotonic at every adjacent coupling value. From $J_0=1/512$ to $J_0=1$, the single-time peaks increase by approximately 51\%, 183\%, and 150\% for $n=1,2,3$, while the two-time peaks increase by approximately 67\%, 91\%, and 85\%. The first-order two-time peak therefore has the larger relative endpoint gain, whereas for $n=2$ and $n=3$ the single-time peaks are more sensitive to coherent coupling. These endpoint changes complement Table~\ref{tab:logavg}, which integrates over dissipation at three representative couplings; they should not be read as proof of strict monotonicity across every adjacent coupling point.

\subsection{Dissipation as a Task-Dependent Control Parameter}
For all three displayed coupling strengths, both memory types generally attain their largest capacities at intermediate dissipation. This reflects a fading-memory balance: weak decay allows input-dependent perturbations to persist, whereas strong decay rapidly suppresses deviations from the steady state. Importantly, the dissipation rate that favours reconstruction depends on the target family and Legendre order. At $J_0=0.5$, for example, the third-order single-time peak occurs near $\gamma=1.48$, while the corresponding two-time peak occurs near $\gamma=2.42$. The two-time capacity also exceeds the single-time capacity over two disjoint intervals despite having the lower overall peak and logarithmic-range average. Dissipation therefore changes not only the amount of accessible temporal information, but also which of the selected temporal functions is most readily decoded by the linear readout.
\section{Discussion}
The results highlight a distinction between retaining information about an individual input and representing a relation between inputs at different times. In reservoir-computing terms, the open quantum system supplies a recurrent temporal feature representation, while the trained linear readout determines which functions of the input history are accessible for a given task. The single-time and two-time targets interrogate different properties of that representation. Their different capacity profiles show that a reservoir cannot be characterized fully by asking only how accurately it reconstructs individual delayed samples.

Across the studied parameter range, single-time memory generally provides the larger peak and logarithmic-range-averaged capacity. The two-time family nevertheless exhibits a different dependence on dissipation and can exceed the single-time family for third-order targets over finite intervals. Coherent exchange also changes the balance between the two tasks: the first-order two-time peak has the larger relative endpoint gain across the full coupling sweep, whereas the higher-order single-time peaks and integrated capacities are more sensitive to coupling. The fact that peak and logarithmic-range averages need not show identical relative trends further indicates that a single scalar summary can conceal differences in the shape and width of task-dependent response profiles.

\cite{Palacios2024,KoraSimon2026,Hahto2025}.
\section{Conclusion}
We characterized a driven-dissipative quantum reservoir computing system as a recurrent learning model for sequential information processing, comparing single-time reconstruction of individual input components with two-time reconstruction of selected current--delayed products. Under matched reservoir dynamics and linear-readout evaluation, single-time memory generally attains higher peak and logarithmic-range-averaged capacity, while two-time memory follows distinct dissipation profiles and can exceed its single-time counterpart for third-order targets over finite parameter intervals. Coherent coupling changes the relative performance in an order-dependent manner. These findings show that input retention and the representation of temporal relations are distinct computational properties, so evaluating a recurrent reservoir with single-time targets alone can leave important aspects of its task-dependent temporal representation uncharacterized. Broader task-aware studies can help clarify how dynamical systems should be assessed and designed for sequential learning.
\section*{Data Availability}
The data supporting the findings of this study are available from the corresponding author upon reasonable request.

\balance
\begingroup\scriptsize
\bibliographystyle{IEEEtran}
\bibliography{references}
\endgroup

\end{document}